\documentclass[9pt,conference]{IEEEtran}
\usepackage{dcase2026}

\usepackage{amsmath,amsfonts,graphicx,booktabs,siunitx}

\title{Evaluating Synthetic Datasets for Sound Event Localization Models}

\name{Christopher Ick, Yi Wu, Magdalena Fuentes, Brian McFee}
\address{Music and Audio Research Lab (MARL), New York University, Brooklyn NY, USA}

\begin{document}

\maketitle

\begin{abstract}
Localization for acoustic sound events in 3D space remains an outstanding challenge for data-driven models.
Despite the promising advances in deep neural network systems for understanding spatial audio, the lack of high quality annotated spatial audio data is a constant bottleneck in training these models.
Recent literature suggests using simulations to augment limited spatial audio datasets, showing strong generalization to real-world evaluation.
However, the limits and conditions for these generalization terms are relatively unexplored.
In this paper, we evaluate synthetic spatial audio data for training localization models across various constrained settings.
We demonstrate a model's ability to generalize to real-world data when trained on synthetic data at a variety of simulation conditions.
We show model performance as a function of depth of simulation, spatial density, and how performance can vary based on room geometry.
Through these studies, we offer practical insights on both synthetic training data, as well as practical considerations for creating high-quality training datasets for localization models.
\end{abstract}


\section{Introduction}
\label{sec:intro}
Sound event localization and detection (SELD) is the process of estimating the ``what,'' ``when,'' and ``where'' of the sounding objects.
Recent approaches have formulated the problem as a joint machine listening task of processing an auditory scene to estimate class and spatiotemporal labels for all sound events in a scene.
This task allows for machine understanding of complex auditory scenes, such as boardroom meetings \cite{lollman18locata}, industrial manufacturing plants \cite{jalayer24manufacturing}, and bioacoustics monitoring \cite{desjonqueres20eco}.
These complex understandings are of increasing importance for assisting the hearing impaired, autonomous robotic agents, and developing immersive VR/AR experiences.

Traditionally, sound event detection (SED) and sound localization are treated as separate subtasks, using distinct, classical approaches.
Early SED models relied on classical machine learning approaches using Gaussian mixture models and hidden Markov models, later transitioning into neural architectures such a convolutional neural networks (CNNs) and recurrent neural networks (RNNs)\cite{mesaros16polysed, adavanne2019localization}.
More modern approaches usually utilize some stacked combination of the two architectures.
Localization models began as parametric beamforming-style approaches that were highly depending on microphone array geometry \cite{valenzise07srp, butko11srp, schmidt86music}, but recent approaches have shown deep neural network (DNN) approaches show more robust performance across a wider range of settings and conditions.
In more challenging settings, such as when multiple sound events overlap spatially or temporally, each task can benefit from the contribution of the other.
While historic approaches have taken parametric approaches to sound event detection~\cite{mesaros16polysed, adavanne2019localization} and localization~\cite{valenzise07srp, butko11srp, schmidt86music}, the joint task of SELD has seen strong performance from DNN-driven models~\cite{politis21dcase}.
A wide range of joint DNN SELD models have shown performance matching, if not exceeding the performance of existing SED/localization approaches \cite{politis21dcase}.

Training deep SELD models requires strongly-annotated spatial audio data~\cite{politis22starss22,shimada23starss23}.
Some datasets instead share room impulse responses (RIRs), multichannel impulse responses that capture the acoustic responses, as well as directional information for an arbitrary sound event for given source/listener geometry~\cite{politis21dataset}, allowing practitioners to generate spatial audio datasets at scale.
However, there still remains a limited number of RIR datasets, due to practical considerations limiting the density of measurements, as well as acoustic setting diversity necessary to train and evaluate robust DNN-based SELD models.
The necessary conditions for a ``good'' training set of spatial audio data are currently undefined, in terms of necessary spatial density, as well as room diversity.

Recent approaches have demonstrated the use of acoustic simulation as a viable alternative to field-processed room impulse responses that still generalize well to real data \cite{ick2023seldsim}.
While perceptually distinct from traditional recorded RIRs, synthetic RIRs generated from geometric simulation are able to accurately model early reflections of an RIR for little computational cost.
While late reflections are important for perceptual similarity, they are spatially diffuse and as such less important for capturing spatial information for an RIR.
As such, simple geometric acoustics can be a promising starting point for trainable localization models, removing the constraints associated with recording real RIRs.
In this paper, through the use of simulated RIRs, we begin to explore the requirements for designing a good dataset for generating data to train SELD models.
In this process, we explore certain parameter settings for geometric simulations necessary for pre-training datasets for SELD model training.

\section{Background}
\label{sec:dataset}
\begin{figure*}[th!]
    \centering
    \includegraphics[width=0.9\textwidth]{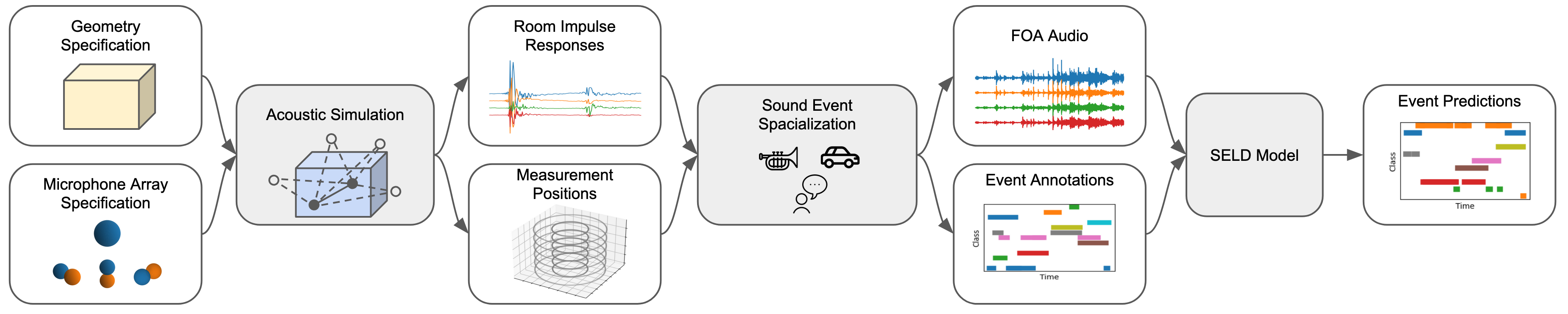}
    \caption{A diagram detailing the experimental framework, starting with geometric and room specifications, using acoustic simulation to generate multichannel RIRs and measurement locations, rendering spatial audio with class/location annotations for sound events, and using this annotated data to make sound event localization predictions.}
    \label{fig:data-flow}
\end{figure*}

\subsection{Ambisonic Impulse Responses}
Classical approaches to localization utilize a microphone array, typically of a fixed orientation, using inter-channel features to estimate direction-of-arrival (DOA).
From a known microphone geometry, incoming sound channels and the relative delay (and other inter-channel characteristics) provide information of the incoming sound events direction-of-arrival (DOA).
Most classical localization strategies utilize some inter-channel features to estimate the DOA of a sound event.
However, these methods are typically developed for a fixed microphone array configuration.
A general solution is to instead model the directional sound field via an \textit{Ambisonics} representation.
Ambisonics is a spatial audio format that encodes a sound field into multiple channels, with directional response patterns corresponding to a spherical harmonics.
Commonly used first-order Ambisonics (FOA) utilizes four channels, with the first channel $w$ corresponding to an omnidirectional response pattern, or zeroth order spherical harmonic.
The remaining three channels, $x,y$ and $z$, correspond to a figure-of-eight response in each of the cardinal directions.
This format has the advantage of not being associated with a particular microphone array geometry, instead, being an estimate of the sound field at a singular point, used to form audio features beneficial to localization~\cite{yasuda20iv}.
Because of the alignment with the first several modes with the Cartesian components, FOA audio is often featurized via an \textit{intensity vector} \cite{yasuda20iv}, defined as follows:

\begin{equation}
    \text{IV}(t,f) = \left[ \begin{array}{l}
            W^* \odot X\\
            W^* \odot Y\\
            W^* \odot Z
   \end{array} \right],
    \label{eq:iv}
\end{equation}

where $W, X, Y$ and $Z$ are the STFT representation of the original FOA signal, $^*$ denotes the complex conjugate, and $\odot$ the elementwise product .
Because the IV corresponds to a DOA of an incoming signal in an anechoic environment, this is often used as a feature in SELD applications.

\subsection{Acoustic Simulation}

The propagation of sound in a room can be estimated via a variety of acoustic simulation methods.
One of the simplest and earliest methods for doing such is the image source method, an approach that models the propagation of sound as a series of rays emanated from a point source~\cite{allen79smallroom}.
The associated distance between the source and an arbitrary listener can be used to compute a relative delay based on the time it would take for the sound to reach the listener.
From here, reflections can be estimated by creating an ``image source'' that's placed at the reflection of the source across the nearest boundary.
The distance from the image source to the listener can be used to estimate the associated delay, in addition to any attenuation effects due to the reflection across the boundary.
From this ``image source'' additional images can be created iteratively, generating a series of reflections that characterize the RIR.
The order of this process is set by the practitioner; because the calculations of new image sources scales exponentially, it's typically expensive to use this method to calculate late reflections.
Given a listener with a directional response, the directivity of these incoming rays are a strong signal for estimating the direction of arrival of a sound source.
This simple geometric approach doesn't account for acoustic effects such as diffusion and diffraction, but because of it's straightforward method for estimating the delay of incoming sounds, it's highly accurate for estimating the direct path and early reflections of an RIR, the directivity of which which contain much of the directional content of an IR.

\section{Synthetic dataset design}

To systematically investigate how different synthetic spatial audio conditions affect localization model performance, we constructed a suite of synthetic datasets using Image-Source Method (ISM) simulations, a method for estimating RIRs, which have shown prior effectiveness for training localization models~\cite{ick2023seldsim}.
Our generation framework combines components from the HARP dataset codebase~\cite{saini2025harp}, Pyroomacoustics~\cite{scheibler18pyroomacoustics}, and SpatialScaper~\cite{roman24spatial}.

We used First-Order Ambisonics (FOA) encoding for all RIRs and soundscapes.
All datasets are rendered with a sampling rate of 24kHz and maximum impulse response length of 0.3 s (7200 samples), per \cite{politis21dataset}.
Six rooms were used for training and three for testing (except for the room geometry conditions), following the TAU Spatial Sound Events 2019 protocol~\cite{adavanne2019localization}.
Each variant of the data set contained 900 training soundscape mixtures and 300 test mixtures.
All materials were drawn from a fixed lookup table, randomly assigned per room, and kept consistent across experimental conditions.

\subsection{Cylindrical Shell Sampling for Source Positions}

We use a cylindrical shell sampling method to generate structured source positions within the room (except under room geometry conditions).
Given room dimensions \( (L_x, L_y, L_z) \), the microphone is positioned at the center of the room in the \( x \)-\( y \) plane and at a fixed height of 1.2 m.
Source positions are arranged in concentric horizontal rings at multiple heights.
The outer radius is defined as \( r_{\text{max}} = 0.9 \cdot \min\left( \frac{L_x}{2}, \frac{L_y}{2} \right) \).
Two concentric rings with radii \( r_1 = r_{\text{max}} \) and \( r_2 = r_{\text{max}} / 2 \) are used.
For each radius \( r \in \{r_1, r_2\} \) and each elevation \( z_i \in \text{linspace}(-L_z/2.5, L_z/2.5, 9) \), a total of \( N = 360 \) sources are placed uniformly around each circle, ensuring 1-degree angular resolution.
The angular steps are defined as \( \theta_k = \frac{2\pi k}{N} \), where \( k = 0, 1, \ldots, N-1 \). Only positions that lie within the room bounds are retained.

\subsection{Sampling Density Conditions}
The baseline simulation employs cylindrical shell sampling with an azimuthal resolution of \( \Delta \theta = 1^\circ \).
To evaluate the effect of angular sampling sparsity, we generated datasets with azimuthal step sizes \( \Delta \theta \in \{10^\circ, 30^\circ, 45^\circ, 90^\circ\} \). 
All other simulation parameters were held constant.
These conditions represent varying levels of spatial sparsity in source placement while maintaining a fixed total number of spatial events throughout training.

\subsection{Reflection Order Conditions}
To evaluate the effect of acoustic simulation complexity, we varied the maximum reflection order \( R \) of the ISM across experiments, with \( R \in \{1, 5, 10\}\). 
Additionally, we included a no-reflection condition to simulate an anechoic-like environment.
This condition captures only the direct sound using FOA encoding, based on the relative direction between source and microphone and the source-to-receiver distance.
Given a source location defined by azimuth \( \theta \) and elevation \( \phi \), the FOA RIR channels are computed using the following encoding functions:
\begin{equation}
W = \frac{1}{\sqrt{2}}, \quad
X = \cos\theta \cos\phi, \quad
Y = \sin\theta \cos\phi, \quad
Z = \sin\phi
\end{equation}
The direct sound is further delayed and attenuated based on the distance \( d \) between the source and the microphone.
The delay is given by \( \tau = \frac{d}{c} \) and the amplitude scaling by \( A = \frac{1}{d} \), where \( c \) denotes the speed of sound.
The dimensions of the room and the materials were kept constant under all conditions, isolating the impact of the maximum reflection order of the ISM rendering.

\subsection{Room Geometry and Sampling Scheme Conditions}
\label{sec:room-geom}
To assess model generalization across architectural and spatial diversity, we procedurally generated a set of 12 rooms categorized by size: 4 small, 4 medium, and 4 large
Each room was defined by dimensions \( (L_x, L_y, L_z) \), sampled from uniform distributions dependent on size.
The room categorization aligns with the range of rooms in the TAU dataset.
For small rooms, \( L_x, L_y \sim \mathcal{U}(4, 10) \) m and \( L_z \sim \mathcal{U}(2.5, 4.5) \) m; for medium rooms, \( L_x \sim \mathcal{U}(12, 20) \) m, \( L_y \sim \mathcal{U}(10, 20) \) m, and \( L_z \sim \mathcal{U}(4, 8) \) m; and for large rooms, \( L_x \sim \mathcal{U}(25, 60) \) m, \( L_y \sim \mathcal{U}(20, 60) \) m, and \( L_z \sim \mathcal{U}(8, 15) \) m.
Materials were assigned randomly from a fixed lookup table. Structured 3D grid sampling was employed to generate source positions around the microphone center.
The microphone was again placed in the center of the room in the \( x \)-\( y \) plane and at a fixed height of 1.2 m.
Grid points were defined relative to the microphone position using Cartesian offsets along the \( x \), \( y \), and \( z \) axes, with a fixed resolution of \( \Delta = 0.25 \) m; specifically, \( x_i \in [-2.5, 2.5] \), \( y_j \in [-2.5, 2.5] \), and \( z_k \in [-1.0, 4.0] \).
Only positions that satisfied the room-boundary constraint were retained, with a 0.1 m margin maintained from each wall.
The evaluation set used a fixed pool of three rooms (one from each size category), while training sets were constructed by incrementally increasing the number of rooms from 3 to 18 (in steps of 3).
The number of training and testing soundscape mixtures was held constant across conditions to isolate the effects of architectural diversity and the spatial sampling scheme.
To prevent data leakage, three rooms (one of each size) were retained from training.

\subsection{Soundscape Generation}
Synthetic RIR datasets were used to generate 60-second FOA-format soundscapes using the SpatialScaper library.
Each soundscape was created by convolving foreground event signals with the corresponding RIRs.
Foreground events were drawn from curated subsets of FSD50K~\cite{fonseca2021fsd50k} and the Free Music Archive~\cite{defferrard2016fma}.
On average, each soundscape included 15 overlapping events, with variability introduced through randomized start times, durations, and spatial positions.

\section{Experiment Setup}
\label{sec:setup}

\begin{figure}[htbp]
    \centering
    \includegraphics[width=0.7\linewidth,trim={0 1.4cm 0 1cm},clip]{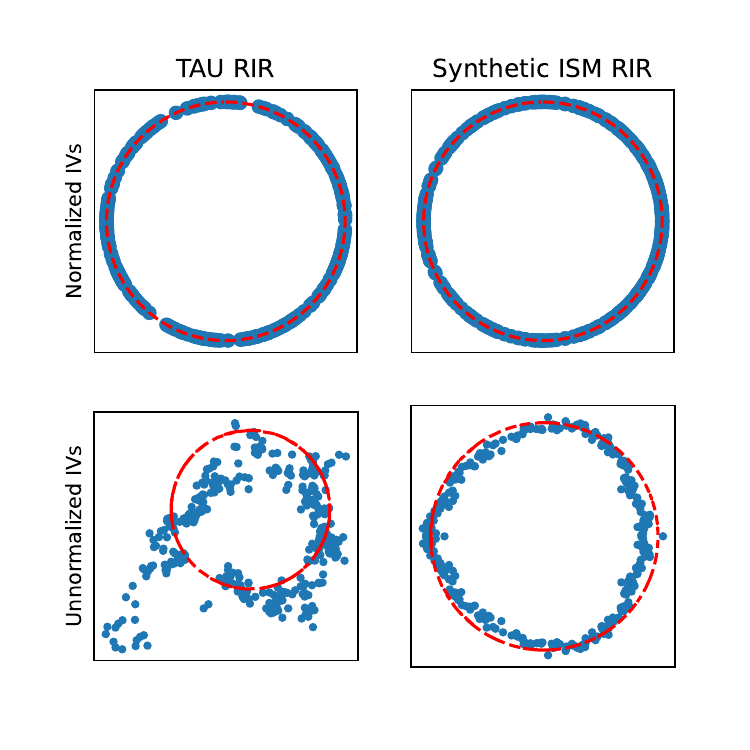}
    \caption{Intensity vectors constructed from real RIRs from the TAU-SRIR dataset (left) and a synthetic RIR generated using the image source method (right) for a source processing in a ring around a listener. The top row shows the radial distribution of the normalized intensity vectors, the bottom row shows the intensity vectors without normalization. The dashed line shows the ground truth trajectory.}
    \label{fig:iv-plot}
\end{figure}

\subsection{Featurization}
To capture a full time, spectral, and spatial representation of our soundscapes, we computed our acoustic features by creating mel-scaled spectrogram of each of the FOA soundscape's four channels, with $T=250$ frames and $F=64$ mel filterbanks \cite{krause24seldnet}.
From these spectrograms, we computed the intensity vectors as in eqn.~\ref{eq:iv}, of the same dimensions, providing us with a $7 \times T \times F$ representation to be fed into our model.
From these spectrograms, we computed the intensity vectors as in \cite{yasuda20iv} of the same dimensions, providing us with a $7 \times T \times F$ representation to be fed into our model.

For the target labels, we pre-computed a Multi-ACCDOA representation originally proposed in \cite{Shimada22multiaccdoa}, augmented with distance estimations introduced in \cite{krause24seldnet}.
These representations capture up to $N=3$ possible sound events at a given Cartesian DOA unit vector for each possible class $C$ and frame $T$, $\mathbf{R} \in \mathbb{R}^{3 \times N \times C \times T}$.
For given event, class and time, the Cartesian DOA $||R_{n,c,t}||=1$; in the case of no event, the norm is instead zero, indicated by a binary detection activation $a_{n,c,t,} \in \{0,1\}$.
Each of these estimates have an associated distance $\mathbf{D} \in \mathbb{R}^{N \times C \times T}$.
The target for each soundscape is the coupled multi-ACCDOA representation and the associated distance estimate $y_{n,c,t} = [a_{n,c,t,}R_{n,c,t},D_{n,c,t}]$.

\subsection{SELDNet Model Training}

The model is trained using a DNN utilizing a convolutional neural network (CNN) utilizing 3 2D CNN blocks, followed by a bidirectional RNN utilizing two blocks of bi-directionaled gated recurrent units (GRUs) two blocks of multi-head attention layers.
The output of the RNN block is fed into a dual-layered fully-connected neural network that outputs a multi-ACCDOA + distance estimate $y_{n,c,t}$.
The model is trained on loss as computed by the Auxiliary Duplicating Permutation Invariant Training (ADPIT) as in \cite{Shimada22multiaccdoa}, permuted along the $N$ tracks to account for variations in track assignments for overlapping events.
For each permutation, the MSE loss is computed for the DOA vector and distance.

\subsection{Evaluation Metrics}
For evaluation metrics, we evaluate a combination of classification metrics and localization metrics \cite{politis21dcase}.
The classification metrics for SED were error rate ($ER$) and F1-measure ($F_1$).
For calculation of these metrics, an event was considered a positive detection if it's estimated DOA was within 20$^\circ$ of a ground truth DOA for any time window.
Localization metrics were only calculated for true positives, averaged across all accurately predicted frame.
Metrics used were average direction-of-arrival error ($DOAE$), as well as average relative distance error $RDE$, defined as $|d-\hat{d}|/d$ for a given ground truth $d$ with an estimate $\hat{d}$.

\section{Results and Analysis}
\label{sec:results}

\subsection{Baseline Simulation Analysis}

\begin{table}[t!]
    \centering
    \caption{SELD performance of models trained with real RIRs compared with synthetic RIRs over variations of sampling density $d_s$ in degrees, and max order of reflections $o_r$.}
    \sisetup{
        detect-weight, %
        mode=text, %
        tight-spacing=true,
        round-mode=places,
        round-precision=2,
        table-format=2.2,
        table-number-alignment=center
        }
    \resizebox{0.5\textwidth}{!}{
    \begin{tabular}{lSSSS}
    \toprule
    Training Set & \multicolumn{1}{c}{$ER\downarrow$} & \multicolumn{1}{c}{$F_1 \uparrow$} & \multicolumn{1}{c}{$LE \downarrow$} & \multicolumn{1}{c}{$RDE \downarrow$} \\
    \midrule
  	TAU-SRIR& 0.766 & 0.151 & 29.4 & 0.314 \\
    ISM $(d_s=1, o_r=20)$ & 0.768 & 0.168 & 26.7 & 0.512\\
    \midrule
    ISM $(d_s=10, o_r=20)$ & 0.820 & 0.092 & 30.7 & 0.303\\
	ISM $(d_s=30, o_r=20)$ & 0.853 & 0.074 & 35.0 & 0.292\\
    ISM $(d_s=45, o_r=20)$ & 0.861 & 0.076 & 38.1 & 0.263\\
    ISM $(d_s=90, o_r=20)$  & 0.880 & 0.034 & 40.3 & 0.404\\
    \midrule
    ISM $(d_s=1, o_r=10)$  & 0.782 & 0.142 & 28.0 & 0.420\\
    ISM $(d_s=1, o_r=5)$  & 0.801 & 0.136 & 27.7 & 0.489\\
    ISM $(d_s=1, o_r=1)$ & 0.795 & 0.113 & 29.7 & 0.535\\
    \bottomrule
    \end{tabular}
    }
    \label{tab:baseline_performance}
\end{table}

\begin{figure}
    \centering
    \includegraphics[width=0.8\linewidth,trim={0 1cm 0 1cm},clip]{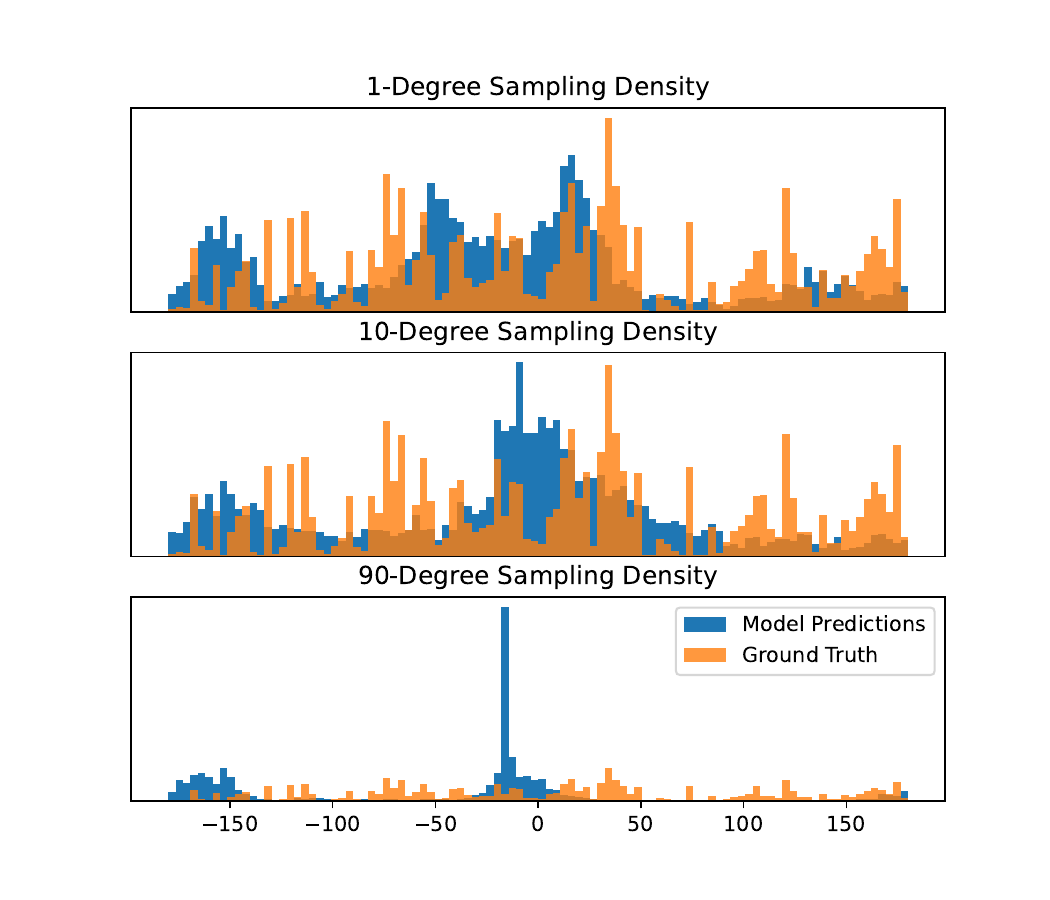}
    \caption{Histograms of the predicted azimuthal angle from models trained on datasets with a variety of sampling density, compared to the ground truth azimuthal angles.}
    \label{fig:density_hist}
\end{figure}

We trained SELD models with soundscapes generated from the TAU-SRIR database, as well as soundscapes generated from synthetic RIRs using the image source method, using a reflection order of 20 at the same spatial density as the TAU-SRIR database (every 1 degree).
We see in table~\ref{tab:baseline_performance} thath the performance of the ISM baseline model across all metrics is relatively similar, except to a ~30\% performance decrease in relative distance error, likely due to our construction of the ISM dataset having less distance diversity than the original training dataset.

We see in fig.~\ref{fig:iv-plot} that synthetic RIRs generated using the image source method have extremely clear directivity in their intensity vectors.
We can see that for a simple procession around a listener in the X-Z plane, that the RIRs clearly capture angular position from all azimuthal angles.
We can see that due to the synthetic nature of the image source method IRs, the IVs are more consistent in their ability to maintain constant magnitude when compared with the real RIRs.

\subsection{Sampling Density Analysis}

We can see that in table~\ref{tab:baseline_performance}, lowering sampling density of our RIRs intuitively leads to worse performance; as we lower our sampling density from 1 degree to 90 degrees, we see that across both classification metrics as well as localization error that our performance decreases.
For larger sampling densities, we see that larger gaps (up to 10 degrees) only lead to a 5 degree loss in localization accuracy, for a 10 times reduction in the number of RIRs needed to sample.
However, at lower sampling densities, we see models diverge in their ability to predict DOAs across a wide range of angles.
This divergence can be seen in fig.~\ref{fig:density_hist}, showing the distribution of azimuthal predictions from our models as we decrease the sampling density.
As the density of our RIR sampling decreases, the model tends to converge towards a central prediction.
This divergence in prediction distribution indicates \textit{poor generalization from an undersampled RIR space}.

\subsection{Reflection Order Results}
Lowering reflection order of our simulations causes minor localization performance decreases in the model's distance estimation, but in general, the localization performance is relatively unchanged.
Despite the significant perceptual effects the mid/late reflections have for human listeners, these evidently do not contribute much towards the spatial characteristics conferred by these RIRs.
Furthermore, the minimally reverberrant conditions from these RIRs still allows for the sound event detection; because the target evaluation set is in a reltively low-reverberance environment,
\textit{the additional calculations of late reflections does not offer a significant benefit in training SELD models}.

\subsection{Generalization Results}

\begin{table}[t!]
    \centering
    \caption{Localization performance in different room conditions as a function of training sets.}
    \sisetup{
        detect-weight, %
        mode=text, %
        tight-spacing=true,
        round-mode=places,
        round-precision=2,
        table-format=2.2,
        table-number-alignment=center
        }
    \resizebox{0.5\textwidth}{!}{
    \begin{tabular}{l SS SS SS}
    \toprule
        & \multicolumn{2}{c}{Small-Eval} & \multicolumn{2}{c}{Medium-Eval} & \multicolumn{2}{c}{Large-Eval}\\
        \cmidrule(lr){2-3}\cmidrule(lr){4-5}\cmidrule(lr){6-7}
        & \multicolumn{1}{c}{$LE \downarrow$} & \multicolumn{1}{c}{$DE \downarrow$} & \multicolumn{1}{c}{$LE \downarrow$} & \multicolumn{1}{c}{$DE \downarrow$} & \multicolumn{1}{c}{$LE \downarrow$} & \multicolumn{1}{c}{$DE \downarrow$}\\
    \midrule
        S Room & 27.68 & 0.64 & 15.93 & 1.34 & 16.43 & 0.81 \\
        M Room & 25.15 & 0.62 & 19.69 & 1.81 & 18.33 & 1.33 \\
        L Room& 27.38 & 1.20 & 17.73 & 0.96 & 19.25 & 0.67 \\
        \midrule
        3 Rooms & 20.93 & 0.74 & 17.24 & 1.01 & 17.77 & 0.76 \\
        6 Rooms & 20.41 & 0.75 & 16.64 & 1.14 & 18.71 & 0.76 \\
        9 Rooms & 21.71 & 0.79 & 17.17 & 1.16 & 19.30 & 0.79 \\
    \bottomrule
    \end{tabular}
    }
    \label{tab:generalization-results}
\end{table}

We can see the performance of SELD models across a variety of evaluation conditions in table~\ref{tab:generalization-results}.
While in certain cases evaluation of models trained on single rooms provides stronger performance, consistent results from multi-room training sets show that multi-room trading encodes a degree of robustness into the model.

We also see that increasing the number and scale of rooms does not significantly increase results.
As described in sec.~\ref{sec:room-geom}, the rooms used in training are drawn from a similar distribution to those in the evaluation set; once we reach the threshold of three rooms, where each evaluation room has at least one similar room in the training set, we don't see significant performance improvements by adding additional training rooms.
This verifies that \textit{the relative similarity to training and evaluation environments is a strong predictor of SELF performance}.

\section{Conclusion}
\label{sec:conclusion}
In this paper, we propose a framework for evaluating qualities of synthetic RIRs and how significant these characteristics are in developing accurate and robust models for SELD.
We show limited prediction performance in the case of low sampling density, suggesting that RIR collection can be done at a larger scale at lower sampling density than currently available datasets.
Additionally, we show that room  diversity contributes to model performance as long as the training set captures the range of conditions seen in the evaluation set; beyond this, adding additional rooms of similar acoustic properties does not further improve performance.
These insights can enable development of better RIR datasets for training SELD models, both using simulated and recorded data; this work also highlights the limitations in evaluation possible with current existing evaluations sets.

\bibliographystyle{IEEEtran}
{\footnotesize\bibliography{refs}}

@string{icassp = "Proc. ICASSP"}

@string{dcase = "Proc. DCASE"}

@INPROCEEDINGS{lollman18locata,
  author={Löllmann, Heinrich W. and Evers, Christine and Schmidt, Alexander and Mellmann, Heinrich and Barfuss, Hendrik and Naylor, Patrick A. and Kellermann, Walter},
  booktitle={2018 IEEE 10th Sensor Array and Multichannel Signal Processing Workshop (SAM)}, 
  title={The LOCATA Challenge Data Corpus for Acoustic Source Localization and Tracking}, 
  year={2018},
  volume={},
  number={},
  pages={410-414},
  doi={10.1109/SAM.2018.8448644}}

@article{jalayer24manufacturing,
title = {ConvLSTM-based Sound Source Localization in a manufacturing workplace},
journal = {Computers \& Industrial Engineering},
volume = {192},
pages = {110213},
year = {2024},
issn = {0360-8352},
doi = {https://doi.org/10.1016/j.cie.2024.110213},
url = {https://www.sciencedirect.com/science/article/pii/S0360835224003346},
author = {Reza Jalayer and Masoud Jalayer and Andrea Mor and Carlotta Orsenigo and Carlo Vercellis}}

@article{desjonqueres20eco,
author = {Desjonquères, Camille and Gifford, Toby and Linke, Simon},
title = {Passive acoustic monitoring as a potential tool to survey animal and ecosystem processes in freshwater environments},
journal = {Freshwater Biology},
volume = {65},
number = {1},
pages = {7-19},
doi = {https://doi.org/10.1111/fwb.13356},
url = {https://onlinelibrary.wiley.com/doi/abs/10.1111/fwb.13356},
eprint = {https://onlinelibrary.wiley.com/doi/pdf/10.1111/fwb.13356},
year = {2020}
}

@Article{mesaros16polysed,
AUTHOR = {Mesaros, Annamaria and Heittola, Toni and Virtanen, Tuomas},
TITLE = {Metrics for Polyphonic Sound Event Detection},
JOURNAL = {Applied Sciences},
VOLUME = {6},
YEAR = {2016},
NUMBER = {6},
ARTICLE-NUMBER = {162},
URL = {https://www.mdpi.com/2076-3417/6/6/162},
ISSN = {2076-3417},
DOI = {10.3390/app6060162}
}

@misc{adavanne2019localization,
      title={Localization, Detection and Tracking of Multiple Moving Sound Sources with a Convolutional Recurrent Neural Network}, 
      author={Sharath Adavanne and Archontis Politis and Tuomas Virtanen},
      year={2019},
      eprint={1904.12769},
      archivePrefix={arXiv},
      primaryClass={cs.SD},
      url={https://arxiv.org/abs/1904.12769}, 
}

@inproceedings{Shimada22multiaccdoa,
    Author = "Shimada, Kazuki and Koyama, Yuichiro and Takahashi, Shusuke and Takahashi, Naoya and Tsunoo, Emiru and Mitsufuji, Yuki",
    title = "{Multi-ACCDOA}: Localizing and Detecting Overlapping Sounds from the Same Class with Auxiliary Duplicating Permutation Invariant Training",
    month = "May",
    year = "2022",
    address = "Singapore, Singapore",
    booktitle = "IEEE International Conference on Acoustics, Speech and Signal Processing (ICASSP)"
}

@inproceedings{krause24seldnet,
    author = "Krause, Daniel A. and Politis, Archontis and Mesaros, Annamaria",
    title = "Sound Event Detection and Localization with Distance Estimation",
    booktitle = "European Signal Processing Conference (EUSIPCO)",
    pages = "286--290",
    year = "2024"
}

@INPROCEEDINGS{valenzise07srp,
  author={Valenzise, G. and Gerosa, L. and Tagliasacchi, M. and Antonacci, F. and Sarti, A.},
  booktitle={2007 IEEE Conference on Advanced Video and Signal Based Surveillance}, 
  title={Scream and gunshot detection and localization for audio-surveillance systems}, 
  year={2007},
  volume={},
  number={},
  pages={21-26},
  doi={10.1109/AVSS.2007.4425280}}

@INPROCEEDINGS{butko11srp,
  author={Butko, Taras and Pla, Fran González and Segura, Carlos and Nadeu, Climent and Hernando, Javier},
  booktitle={2011 19th European Signal Processing Conference}, 
  title={Two-source acoustic event detection and localization: Online implementation in a Smart-room}, 
  year={2011},
  volume={},
  number={},
  pages={1317-1321},
  doi={}}

@ARTICLE{schmidt86music,
  author={Schmidt, R.},
  journal={IEEE Transactions on Antennas and Propagation}, 
  title={Multiple emitter location and signal parameter estimation}, 
  year={1986},
  volume={34},
  number={3},
  pages={276-280},
  doi={10.1109/TAP.1986.1143830}}

@article{politis21dcase,
   title={Overview and Evaluation of Sound Event Localization and Detection in DCASE 2019},
   volume={29},
   ISSN={2329-9304},
   url={http://dx.doi.org/10.1109/TASLP.2020.3047233},
   DOI={10.1109/taslp.2020.3047233},
   journal={IEEE/ACM Transactions on Audio, Speech, and Language Processing},
   publisher={Institute of Electrical and Electronics Engineers (IEEE)},
   author={Politis, Archontis and Mesaros, Annamaria and Adavanne, Sharath and Heittola, Toni and Virtanen, Tuomas},
   year={2021},
   pages={684–698} }

@inproceedings{politis22starss22,
    author = "Politis, Archontis and Shimada, Kazuki and Sudarsanam, Parthasaarathy and Adavanne, Sharath and Krause, Daniel and Koyama, Yuichiro and Takahashi, Naoya and Takahashi, Shusuke and Mitsufuji, Yuki and Virtanen, Tuomas",
    title = "{STARSS22}: {A} dataset of spatial recordings of real scenes with spatiotemporal annotations of sound events",
    booktitle = "Proceedings of the 8th Detection and Classification of Acoustic Scenes and Events 2022 Workshop (DCASE2022)",
    address = "Nancy, France",
    month = "November",
    year = "2022",
    pages = "125--129",
    url = "https://dcase.community/workshop2022/proceedings"
}

@inproceedings{shimada23starss23,
    author = "Shimada, Kazuki and Politis, Archontis and Sudarsanam, Parthasaarathy and Krause, Daniel A. and Uchida, Kengo and Adavanne, Sharath and Hakala, Aapo and Koyama, Yuichiro and Takahashi, Naoya and Takahashi, Shusuke and Virtanen, Tuomas and Mitsufuji, Yuki",
    editor = "Oh, A. and Neumann, T. and Globerson, A. and Saenko, K. and Hardt, M. and Levine, S.",
    booktitle = "Advances in Neural Information Processing Systems",
    pages = "72931--72957",
    publisher = "Curran Associates, Inc.",
    title = "{STARSS23}: An Audio-Visual Dataset of Spatial Recordings of Real Scenes with Spatiotemporal Annotations of Sound Events",
    url = "https://proceedings.neurips.cc/paper\_files/paper/2023/hash/e6c9671ed3b3106b71cafda3ba225c1a-Abstract-Datasets\_and\_Benchmarks.html",
    volume = "36",
    year = "2023"
}

@inproceedings{politis21dataset,
    author = "Politis, Archontis and Adavanne, Sharath and Krause, Daniel and Deleforge, Antoine and Srivastava, Prerak and Virtanen, Tuomas",
    title = "A Dataset of Dynamic Reverberant Sound Scenes with Directional Interferers for Sound Event Localization and Detection",
    booktitle = "Proceedings of the 6th Detection and Classification of Acoustic Scenes and Events 2021 Workshop (DCASE2021)",
    address = "Barcelona, Spain",
    month = "November",
    year = "2021",
    pages = "125--129",
    isbn = "978-84-09-36072-7",
    doi. = "10.5281/zenodo.5770113",
    url = "https://dcase.community/workshop2021/proceedings"
}

@misc{ick2023seldsim,
      title={Leveraging Geometrical Acoustic Simulations of Spatial Room Impulse Responses for Improved Sound Event Detection and Localization}, 
      author={Christopher Ick and Brian McFee},
      year={2023},
      eprint={2309.03337},
      archivePrefix={arXiv},
      primaryClass={eess.AS},
      url={https://arxiv.org/abs/2309.03337}, 
}

@INPROCEEDINGS{yasuda20iv,
  author={Yasuda, Masahiro and Koizumi, Yuma and Saito, Shoichiro and Uematsu, Hisashi and Imoto, Keisuke},
  booktitle={ICASSP 2020 - 2020 IEEE International Conference on Acoustics, Speech and Signal Processing (ICASSP)}, 
  title={Sound Event Localization Based on Sound Intensity Vector Refined by Dnn-Based Denoising and Source Separation}, 
  year={2020},
  volume={},
  number={},
  pages={651-655},
  doi={10.1109/ICASSP40776.2020.9054462}}

@article{allen79smallroom,
    author = {Allen, Jont B. and Berkley, David A.},
    title = "{Image method for efficiently simulating small‐room acoustics}",
    journal = {The Journal of the Acoustical Society of America},
    volume = {65},
    number = {4},
    pages = {943-950},
    year = {1979},
    month = {04},
    issn = {0001-4966},
    doi = {10.1121/1.382599},
    url = {https://doi.org/10.1121/1.382599},
    eprint = {https://pubs.aip.org/asa/jasa/article-pdf/65/4/943/11426543/943\_1\_online.pdf},
}

@misc{saini2025harp,
    title={HARP: A Large-Scale Higher-Order Ambisonic Room Impulse Response Dataset},
    author={Shivam Saini and Jürgen Peissig},
    year={2025}, eprint={2411.14207},
    archivePrefix={arXiv},
    primaryClass={cs.SD},
    url={https://arxiv.org/abs/2411.14207}, }

@inproceedings{scheibler18pyroomacoustics,
   title={Pyroomacoustics: A Python Package for Audio Room Simulation and Array Processing Algorithms},
   url={http://dx.doi.org/10.1109/ICASSP.2018.8461310},
   DOI={10.1109/icassp.2018.8461310},
   booktitle={2018 IEEE International Conference on Acoustics, Speech and Signal Processing (ICASSP)},
   publisher={IEEE},
   author={Scheibler, Robin and Bezzam, Eric and Dokmanic, Ivan},
   year={2018},
   month=apr, pages={351–355} }

@inproceedings{roman24spatial,
  title={Spatial Scaper: a library to simulate and augment soundscapes for sound event localization and detection in realistic rooms},
  author={Roman, Iran R and Ick, Christopher and Ding, Sivan and Roman, Adrian S and McFee, Brian and Bello, Juan P},
  booktitle={IEEE International Conference on Acoustics, Speech and Signal Processing (ICASSP)},
  year={2024},
  organization={IEEE}
}

@article{fonseca2021fsd50k,
  title={Fsd50k: an open dataset of human-labeled sound events},
  author={Fonseca, Eduardo and Favory, Xavier and Pons, Jordi and Font, Frederic and Serra, Xavier},
  journal={IEEE/ACM Transactions on Audio, Speech, and Language Processing},
  volume={30},
  pages={829--852},
  year={2021},
  publisher={IEEE}
}

@article{defferrard2016fma,
  title={FMA: A dataset for music analysis},
  author={Defferrard, Micha{\"e}l and Benzi, Kirell and Vandergheynst, Pierre and Bresson, Xavier},
  journal={arXiv preprint arXiv:1612.01840},
  year={2016}
}

\end{document}